\documentclass[%
 aip, pop,
 amsmath,amssymb,
 reprint,%
]{revtex4-1}

\usepackage{graphicx}% Include figure files
\usepackage{dcolumn}% Align table columns on decimal point
\usepackage{bm}% bold math
\usepackage[mathlines]{lineno}% Enable numbering of text and display math
\usepackage[utf8]{inputenc}
\usepackage[T1]{fontenc}
\usepackage{mathptmx}
\usepackage{etoolbox}

\usepackage{xcolor}

\makeatletter
\def\@email#1#2{%
 \endgroup
 \patchcmd{\titleblock@produce}
  {\frontmatter@RRAPformat}
  {\frontmatter@RRAPformat{\produce@RRAP{*#1\href{mailto:#2}{#2}}}\frontmatter@RRAPformat}
  {}{}
}%
\makeatother
\begin{document}

\preprint{AIP/123-QED}

\title[Heating in Asymmetric Reconnection]{Electron and ion heating and the energy partition in asymmetric antiparallel magnetic reconnection}
% Force line breaks with \\
\author{Alexandra Abova-Volkova}
\email{aa00037@mix.wvu.edu}
 \affiliation{Department of Physics and Astronomy, West Virginia University, Morgantown, WV 26506, USA}%Lines break automatically or can be forced with \\
\author{P. A. Cassak}%
\affiliation{Department of Physics and Astronomy, Clemson University, Clemson, SC 29634, USA}
%\\This line break forced with \textbackslash\textbackslash
%

\author{C. C. Haggerty}
% \homepage{http://www.Second.institution.edu/~Charlie.Author.}
\affiliation{Department of Physics and Astronomy, University of Iowa, Iowa City, IA 54224, USA}
\affiliation{Institute for Astronomy, University of Hawai`i at M$\overline{\rm a}$noa, Honolulu, HI 96822, USA}
%\affiliation{Institute for Astronomy, University of Hawai`i at M$\overline{\rm a}$noa, Honolulu, HI 96822, USA}
%\\This line break forced% with \\
%

\author{M. A. Shay}
% \homepage{http://www.Second.institution.edu/~Charlie.Author.}
\affiliation{Department of Physics and Astronomy, University of Delaware, Newark, DE 19716, USA}
%\\This line break forced% with \\
%

\date{\today}% It is always \today, today,
             %  but any date may be explicitly specified

\begin{abstract}
Magnetic reconnection at many settings including Earth's dayside magnetopause involves magnetic field, density, and/or temperature asymmetries in plasmas on the two sides of the reconnection site. An outstanding question is how the energy input to steady-state asymmetric reconnection is partitioned into various energies downstream of the reconnection site. Previous satellite observations suggest ion and electron temperatures increase an amount proportional to the magnetic enthalpy per particle. In a previous study, a control volume analysis was used to quantify the energy partition in symmetric or asymmetric reconnection. These theoretical results were tested using symmetric reconnection using two-dimensional particle-in-cell simulations, finding that the electron temperature increases obey the scaling found in observations. Their study did not numerically test electron heating in asymmetric reconnection.
%In a previous study, a control volume analysis quantified the energy partition in symmetric or asymmetric reconnection. They confirmed using two-dimensional particle-in-cell simulations that the ion and electron temperature increases obey the observed scaling in symmetric reconnection, but that study did not include asymmetric reconnection simulations. 
Here, we revisit the control volume analysis and make several key advances. First, we do not assume pressure tensors are isotropic as was done previously. Second, we show from first principles that the fluxes arising in the energy partition analysis should be weighted differently than previously thought, namely by the number density flux. Third, we retain the heat flux density and the downstream Poynting flux in the analysis. We perform a particle-in-cell study of antiparallel asymmetric reconnection with different asymmetries. Our results for the ion and electron temperature increase largely agree with previous predictions, with proportionality constants agreeing with previous symmetric reconnection simulations and satellite observations. Our results support the assumption that the heating relations for symmetric reconnection hold in asymmetric reconnection. This study has important implications for planetary magnetospheres, the solar wind, and the heliospheric current sheet. 
\end{abstract}

\maketitle

%\begin{quotation}
%The ``lead paragraph'' is encapsulated with the \LaTeX\ 
%\verb+quotation+ environment and is formatted as a single paragraph before the first section heading. 
%(The \verb+quotation+ environment reverts to its usual meaning after the first sectioning command.) 
%Note that numbered references are allowed in the lead paragraph.
%
%The lead paragraph will only be found in an article being prepared for the journal \textit{Chaos}.
%\end{quotation}

\section{Introduction}
\label{sec:intro}

Magnetic reconnection is a process that converts magnetic energy to kinetic and internal energy via a change in the connectivity of the magnetic field \cite{dungey_1953,parker_1958,sweet_1958,zweibel2009magnetic}. An important unresolved question about the reconnection process is how the energy conversion during reconnection is ``partitioned'', {\it i.e.,} how much of the magnetic energy released by reconnection goes into different downstream energy forms such as kinetic energy and internal energy of the ions and the electrons \cite{birn_2005,birn2010scaling}. The energy partition is described more precisely in terms of changes between the incoming and outgoing energy flux densities -- Poynting flux ({\it i.e.,} the magnetic enthalpy flux density), kinetic energy flux density, plasma enthalpy flux density, and heat flux density -- because in the steady-state the energy densities themselves do not change in time, so the conversion of energy fluxes is the appropriate measure of changes to the energies (effectively, in the reference frame comoving with the species of the plasma). In this study, we focus on the energy partition locally near the reconnection site, not the broader and also important question about how the local energy partition impacts the downstream meso- and macro-scale physics.

There have been numerous studies into the energy partition of reconnection. We first review studies of symmetric reconnection, the simplest configuration of reconnection for which the plasma parameters (magnetic field, number density, electron and ion temperature) on the two upstream sides of the reconnection site are the same. For resistive reconnection, a simple extension of the Sweet-Parker scaling analysis reveals that there is an equipartition of the incoming magnetic enthalpy into bulk kinetic and internal energy \cite{Priest00}. It was shown in fluid and kinetic simulations that the dominant contribution to plasma enthalpy flux density change came from the kinetic energy flux density \cite{birn_2005}.  However, in hybrid particle-in-cell (PIC) simulations, it was found that the incoming magnetic enthalpy was not equipartitioned like it is in resistive reconnection. The amount going to heating the ions depended on the upstream plasma parameters, and the ion enthalpy flux can dominate the downstream fluxes \cite{aunai_2011}. Observationally, it was shown using Cluster satellites in Earth's magnetotail that the downstream region was dominated by ion enthalpy flux \cite{eastwood_energy_2013}. The partition was measured in the Magnetic Reconnection eXperiment (MRX), and they found that half the magnetic energy was converted to particle energy, with ions gaining double the energy gained by electrons \cite{yamada2014conversion,yamada2015study}.  In (symmetric) magnetotail reconnection, the presence of cold ions did not change the overall energy partition, but hot ions gained more of the incoming energy than cold ions \cite{dargent2023energy}. Recently, Parker Solar Probe was used to study the energy partition at the heliospheric current sheet, finding that the incoming magnetic energy goes mostly to ion bulk flow and ion internal energy \cite{eastwood2026magnetic}.  

A more complicated configuration of reconnection is asymmetric, for which the plasma parameters differ on the two upstream sides of the reconnection site. Asymmetric reconnection typically is the configuration at Earth's dayside magnetopause, with the plasma in Earth's magnetosheath typically having weaker magnetic fields and significantly higher densities than the magnetospheric plasma \cite{levy64a,phan_1996}. In Earth's magnetosphere, reconnection at the dayside magnetopause initiates the Dungey global convection cycle that induces reconnection in the magnetotail, driving the aurora and numerous space weather processes \cite{dungey_interplanetary_1961,eastwood2008science}. Asymmetric reconnection also takes place in other settings, including occasionally in Earth's magnetotail \cite{oieroset_2004}, the solar wind \cite{gosling2006petschek}, the heliospheric current sheet \cite{phan2025parker}, the solar corona \cite{murphy2012asymmetric}, fusion devices and other laboratory experiments \cite{Mirnov06,Murphy08,yamada2018two,rosenberg2015laboratory}, and astrophysical settings \cite{mbarek2022relativistic}.  The energy partition in asymmetric reconnection requires its own study, as it may be quantitatively or even qualitatively different than in symmetric reconnection.

There have been relatively few studies of the energy partition for asymmetric reconnection. 
%, but the energy partition in asymmetric reconnection, requires its own study as it may be quantitatively or even qualitatively different. 
A control volume (Sweet-Parker-like) analysis of the energy partition in asymmetric reconnection was systematically carried out within the magnetohydrodynamic model \cite{birn2010scaling}. They found that even in asymmetric reconnection, there is an equipartition between the downstream bulk and thermal/internal energy as in the symmetric case. However, the hybrid simulation study discussed previously also showed there is a lack of equipartition in the asymmetric case \cite{aunai_2011}. Observations from the Time History of Events and Macroscale Interactions during Substorms (THEMIS) satellites were used to study heating at Earth's dayside magnetopause of electrons \cite{phan_electron_2013} and ions \cite{phan_ion_2014}.  In both studies, it was hypothesized that the gain in temperature is proportional to the ion mass times the upstream asymmetric Alfv\'en speed squared (the incoming magnetic enthalpy per particle) \cite{cassak_scaling_2007}, and the observational data was empirically found to be in excellent agreement with this hypothesis.  It was found that the change in electron and ion temperatures was approximately 2\% of the incoming magnetic enthalpy for electrons and 13\% for ions.  
%The 13\% partition to ions was in agreement with a previous study of ion heating in anti-parallel reconnection in the solar wind resulting from ion-pickup and Fermi acceleration \cite{drake_ion_2009}. 
A control volume analysis of asymmetric reconnection demonstrated that one can define an effective upstream temperature using a particular weighting of the upstream number densities and temperatures \cite{shay_electron_2014}.  This effective temperature is what the temperature in the downstream region would be if there was no heating during reconnection.  
%The authors numerically studied electron heating during symmetric reconnection using PIC simulations and found excellent agreement with observations \cite{phan_electron_2013}.  Further symmetric reconnection simulations found that the ion heating agreed well with the observations, with the caveat that if the electrons are much hotter than the ions then they can get more of the energy partition than if the ions are hotter \cite{haggerty_competition_2015}. These results provided numerical evidence that simulations can reproduce the heating amounts seen in observations, but they were done for symmetric reconnection while the dayside magnetopause observations were for asymmetric reconnection. 

Interestingly, the 13\% partition to ion temperature in Ref. \cite{phan_ion_2014} is in agreement with a previous study of ion heating in anti-parallel reconnection in the solar wind resulting from ion-pickup and Fermi acceleration \cite{drake_ion_2009}, which importantly suggests that the energy partition to ion temperature could be the same for symmetric and asymmetric reconnection. Furthermore, in Ref.~\cite{shay_electron_2014}, the authors numerically studied electron heating during symmetric reconnection using PIC simulations and found excellent agreement with observations of asymmetric reconnection \cite{phan_electron_2013}, again suggesting the partition could be the same for symmetric and asymmetric reconnection.  Further symmetric reconnection simulations found that the ion heating agreed well with the observations, with the caveat that if the electrons are much hotter than the ions then they can get more of the energy partition than if the ions are hotter \cite{haggerty_competition_2015}. These results provide numerical evidence that simulations can reproduce the heating amounts seen in observations, and give tantalizing suggestions that the partition is the same for symmetric and asymmetric reconnection.

We are unaware of any systematic numerical studies of plasma heating and its contribution to the energy partition for asymmetric reconnection. Such a study would be important to provide theoretical and numerical scrutiny of the hypothesis in Ref.~\cite{phan_electron_2013} and to understand the qualitative and quantitative consequences on the energy partition due to the reconnection being asymmetric. In particular, in Ref.~\cite{phan_electron_2013}, the electron temperatures were measured as the average value of the temperature during a crossing, while in Ref.~\cite{phan_ion_2014} the temperatures were measured as the density-weighted values, {\it i.e.,} the average pressure divided by the average density. It is not clear at the current time which, if either, should be preferred. Moreover, with the exception of Ref.~\cite{aunai_2011}, previous studies have assumed the plasma species are isotropic with an adiabatic equation of state, but weakly collisional plasmas in most space reconnection sites are not expected to be adiabatic. 

In this study, we address a portion of the problem by theoretically and numerically investigating the energy partition in asymmetric reconnection and the portion that goes to ion and electron heating. First, we perform a control volume analysis that goes beyond previous efforts in a number of key ways: (1) we treat the plasma fully kinetically, so we retain the full pressure tensor and there is no assumption that the plasma is adiabatic with a ratio of specific heats of 5/3; (2) we retain the downstream Poynting flux and the upstream and downstream heat fluxes in the analysis, revealing how the upstream heat fluxes are weighted in asymmetric reconnection; and (3) we first perform the analysis without using any scaling arguments, which reveals that the weighting of the average values should be by the number density flux as opposed to solely the number density or the values themselves as employed in previous studies. Numerically, we use a suite of PIC simulations with different upstream asymmetries and find that the ion and electron heating are in quite good agreement with the hypothesis employed in Refs.~\cite{phan_electron_2013} and \cite{phan_ion_2014} in their observational study of heating at Earth's dayside magnetopause that the heating is proportional to the ion mass times the upstream asymmetric Alfv\'en speed squared.

The layout of this paper is as follows. In Sec.~\ref{sec:theoryasymT}, we perform a systematic control volume analysis for the energy partition in two-dimensional (2D) steady-state asymmetric reconnection. In Sec.~\ref{sec:sim}, we describe the PIC simulations employed in this study. In Sec.~\ref{sec:results}, we present results from our numerical simulations on the increases in electron and ion temperatures, in addition to the directly calculated increase in the electron and ion enthalpy flux per particle.  In Sec.~\ref{sec:discussion}, we compare our results to previous work, including previous symmetric reconnection simulations and previous satellite observations.  In addition, we argue that the theoretical analysis suggests that the substructure of the diffusion region as governed by the upstream asymmetries play an important role in the energy partition of asymmetric reconnection, especially the location of the stagnation point \cite{cassak_scaling_2007}. Finally, in Sec.~\ref{sec:conc}, we draw conclusions of this study and its implications for naturally occurring reconnection in the magnetospheres of Earth and other planets, the solar wind, and the heliospheric current sheet.

\section{Theory of the Energy Partition in Asymmetric Reconnection}
\label{sec:theoryasymT}

Here, we perform an analysis of the energy partition during reconnection from first principles that applies to symmetric or asymmetric reconnection. Our treatment mirrors, and generalizes, the analysis from Ref.~\cite{shay_electron_2014}. 

Adding the second velocity moment of the Vlasov equation for all species to Poynting's theorem gives an expression of conservation of energy in the system, expressed as [{\it e.g.}, \cite{yang2017energy}]
\begin{equation}
    \frac{\partial E_{\rm tot}}{\partial t}
    +\nabla\cdot\left[{\bf S}+\sum_\sigma\left( \frac{}{} {\bf K}_\sigma+ {\bf H}_\sigma +{\bf Q_\sigma} \frac{}{} \right)\right] = 0,
    \label{eq:etransport}
\end{equation}
where $E_{\rm tot} = E_{EM} + \sum_\sigma (E_{\sigma, K} + E_{\sigma, \rm int})$ is the total energy density, $E_{EM} = (E^2 + B^2)/8\pi$ is the electromagnetic energy density (in cgs units), ${\bf E}$ and ${\bf B}$ are the electric and magnetic field, respectively, $E_{\sigma, K} = (1/2) m_\sigma n_\sigma u_\sigma^2$ is the bulk kinetic energy density of species $\sigma$, $m_\sigma$ is the mass of the constituents of the species, $n_\sigma = \int f_\sigma d^3v$ is the species number density, $f_\sigma$ is the species phase space density, ${\bf v}$ is the velocity space coordinate, ${\bf u}_\sigma = (1/n_\sigma) \int {\bf v} f_\sigma d^3v$ is the species bulk flow velocity, $E_{\sigma,\rm int} = \int (1/2) m_\sigma v_\sigma^{\prime 2} f_\sigma d^3v$ is the species internal energy density, ${\bf v}_\sigma^\prime = {\bf v} - {\bf u}_\sigma$ is the species peculiar (random) velocity, ${\bf S} = (c/4\pi) {\bf E} \times {\bf B}$ is the Poynting vector, ${\bf K}_\sigma = E_{\sigma, K} {\bf u}_\sigma$ is the species bulk kinetic energy flux density, ${\bf H}_\sigma$ is the species enthalpy flux density, and ${\bf Q}_\sigma = \int (1/2) m_\sigma v_\sigma^{\prime 2} {\bf v}_\sigma^\prime f_\sigma d^3v$ is the species vector heat flux density.  In most previous works including Ref.~\cite{shay_electron_2014}, the species enthalpy flux density was defined as ${\bf H}_\sigma = (E_{\sigma,{\rm int}} + P_\sigma){\bf u}_\sigma$, where $P_\sigma = (1/3)\int m_\sigma v_{\sigma}^{\prime 2} f_\sigma d^3v$ is the species scalar pressure, since the plasma species were assumed to be isotropic. Here, we do not assume pressure tensors are isotropic, so the species enthalpy flux density is in general given by ${\bf H}_\sigma = (E_{\sigma,{\rm int}} {\bf I} + {\bf P}_\sigma) \cdot {\bf u}_\sigma$, where ${\bf I}$ is the identity tensor and ${\bf P}_\sigma$ is the species pressure tensor with its $jk$'th element given by $P_{jk,\sigma} = \int m_\sigma v_{j,\sigma}^\prime v_{k,\sigma}^\prime f_\sigma d^3v$.

We follow Ref.~\cite{shay_electron_2014} by doing a control volume analysis on the entire ({\it i.e.}, ion) diffusion region.  As is standard, we assume the system is in a steady state, so the $\partial/\partial t$ term in Eq.~(\ref{eq:etransport}) vanishes. For simplicity, we assume there is no out-of-plane (guide) magnetic field, and we assume the system is 2D. We let the control volume be a rectangular box of half-length $L$ in the outflow ($x$) direction and half-thickness $\delta$ in the inflow ($y$) direction. We define the two upstream edges as the ``1" side at the bottom and the ``2" side at the top, and ``out" on the two downstream edges, assumed to be symmetric for simplicity. See Fig.~1 of Ref.~\cite{shay_electron_2014} for an illustration of the control volume.

Applying the control volume analysis by integrating Eq.~(\ref{eq:etransport}) over the entire control volume and using Gauss' divergence theorem gives
\begin{eqnarray}
    \int_1 dx \left[ S_{y1}+\sum_\sigma \left( K_{\sigma,y1}+ H_{\sigma,y1} + Q_{\sigma, y1} \right) \right] \nonumber \\ +\int_2 dx \left[ S_{y2} + \sum_\sigma \left(K_{\sigma,y2} + H_{\sigma,y2} + Q_{\sigma,y2} \right) \right] \nonumber \\   
    = 2 \int_{\rm out} dy \left[ S_{x, \rm out}+\sum_\sigma\left(K_{\sigma,x, \rm out}+H_{\sigma, x, {\rm out}} + Q_{\sigma,x,{\rm out}}\right)\right].
    \label{eq:cva1}
\end{eqnarray}
In writing this expression, the subscript on the integrals denotes the side being integrated over.  The flux densities are defined as positive on the upstream edges if coming into the control volume and positive on the downstream edges if going out of the control volume.  

Using an approach with commonalities to Ref.~\cite{aunai_2011}, we define the average of an arbitrary quantity $\phi_1$ on the upstream edge as $\overline{\phi_1} = (1/2L) \int_1 dx \phi_1$ with an analogous expression for side 2, and we define the average over a downstream edge as $\overline{\phi_{{\rm out}}} = (1/2\delta)\int_{{\rm out}} dy \phi_{{\rm out}}$.  Then, without further approximation, Eq.~(\ref{eq:cva1}) becomes
\begin{eqnarray}
    \overline{S_{y1}} + \overline{S_{y2}} + \sum_\sigma \left( \overline{K_{\sigma,y1}} + \overline{K_{\sigma,y2}} + \overline{H_{\sigma,y1}} + \overline{H_{\sigma,y2}} + \overline{Q_{\sigma,y1}} + \overline{Q_{\sigma,y2}} \right) \nonumber \\   
    = \frac{2 \delta}{L} \left[ \overline{S_{x, \rm out}}+\sum_\sigma\left(\overline{K_{\sigma,x, \rm out}}+\overline{H_{\sigma, x, {\rm out}}} + \overline{Q_{\sigma,x,\rm out}}\right)\right].
    \label{eq:cva2}
\end{eqnarray}

To eliminate $\delta/L$, we use a similar control volume analysis on the ion continuity equation. Using $\partial n_i/\partial t + \nabla \cdot (n_i{\bf u}_i) = 0$, the control volume analysis analogous to Eq.~(\ref{eq:cva2}) gives
\begin{equation}
    \overline{n_{i1} u_{i,y1}} + \overline{n_{i2} u_{i,y2}} = \frac{2\delta}{L} \overline{n_{i,{\rm out}} u_{i,x,{\rm out}}}. \label{eq:cvacont}
\end{equation}
In what follows, we assume the ions are singly charged, so we drop the ``i" from the density subscript because the density of each species is approximately equal by quasineutrality. Eliminating $2\delta/L$ from Eq.~(\ref{eq:cva2}) using Eq.~(\ref{eq:cvacont}) gives
\begin{eqnarray}
    \overline{S_{y1}} + \overline{S_{y2}} + \sum_\sigma \left(  \overline{K_{\sigma,y1}} + \overline{K_{\sigma,y2}} +\overline{H_{\sigma,y1}} + \overline{H_{\sigma,y2}} + \overline{Q_{\sigma,y1}} +  \overline{Q_{\sigma,y2}} \right) \nonumber \\   
    = \left(\frac{\overline{n_{1} u_{i,y1}} + \overline{n_{2} u_{i,y2}}}{\overline{n_{{\rm out}} u_{i,x,{\rm out}}}} \right) \left[ \overline{S_{x, \rm out}}+\sum_\sigma\left(\overline{K_{\sigma,x, \rm out}}+\overline{H_{\sigma, x, {\rm out}}} + \overline{Q_{\sigma,x,\rm out}}\right)\right].
    \label{eq:cva3}
\end{eqnarray}

Next, we simplify the previous expression using the definition of the Poynting vector at the two upstream edges of the control volume, $S_{y1} = (c/4\pi) E_z B_{x1}$ with a similar expression for the 2 side, where $E_z$ is the reconnection electric field.  In steady-state 2D reconnection, $E_z$ is uniform, so $\overline{S_{y1}} = (c/4\pi) E_z \overline{B_{x1}}$ with an analogous expression for $\overline{S_{y2}}$.  The spatial average of Ohm's law along the upstream edges of the control volume give $c E_z = \overline{u_{i,y1}B_{x1}} = \overline{u_{i,y2}B_{x2}}$. Here, we drop the $(c/4\pi) E_x B_{y1}$ term from the Poynting vector and the $u_{i,x1}B_{y1}/c$ term from the ideal Ohm's law on the upstream edges because they are second order small (at the 1\% level if the reconnection rate is 0.1). Substituting for the upstream Poynting vector into Eq.~(\ref{eq:cva3}) and dividing the whole result by appropriate forms of $cE_{z}$ gives
\begin{eqnarray}
    \frac{\overline{B_{x1}}}{4\pi} & + & \frac{\overline{B_{x2}}}{4\pi} + \sum_\sigma \left(\frac{\overline{K_{\sigma,y1}}}{\overline{u_{i,y1}B_{x1}}} + \frac{\overline{K_{\sigma,y2}}}{\overline{u_{i,y2}B_{x2}}} +  \frac{\overline{H_{\sigma,y1}}}{\overline{u_{i,y1}B_{x1}}} + \frac{\overline{H_{\sigma,y2}}}{\overline{u_{i,y2}B_{x2}}} \right. \nonumber \\  & + &  \left. \frac{\overline{Q_{\sigma,y1}}}{\overline{u_{i,y1}B_{x1}}} + \frac{\overline{Q_{\sigma,y2}}}{\overline{u_{i,y2}B_{x2}}} \right) \nonumber \\    
    & = & \left(\frac{\overline{n_{1} u_{i,y1}}}{\overline{u_{i,y1}B_{x1}}} + \frac{\overline{n_{2} u_{i,y2}}}{\overline{u_{i,y2}B_{x2}}} \right) \frac{1}{\overline{n_{{\rm out}} u_{i,x,{{\rm out}}}}} \nonumber \\& &  \left( \overline{S_{x, \rm out}}+\sum_\sigma\left(\overline{K_{i,x, \rm out}}+\overline{H_{\sigma, x, out}} + \overline{Q_{\sigma,x,\rm out}}\right)\right).
    \label{eq:cva4}
\end{eqnarray}
Dividing both sides of the previous equation by the first term in parentheses on the right-hand side and rearranging the terms gives 
\begin{equation}
    m_i \overline{v_{A,{\rm asym}}^2} = \sum_\sigma \left( \overline{\Delta {\mathsf K}_{\sigma,{\rm asym}}} + \overline{\Delta {\mathsf H}_{\sigma,{\rm asym}}} + \overline{\Delta {\mathsf Q}_{\sigma,{\rm asym}}} \right) + \frac{\overline{S_{x, \rm out}}}{\overline{n_{{\rm out}} u_{i,x,{\rm out}}}},
    \label{eq:cva5}
\end{equation}
where
\begin{eqnarray}
\overline{v_{A, \rm asym}^2} & = & \left( \frac{\overline{u_{i,y1}B_{x1}} \ \overline{u_{i,y2}B_{x2}}}{\overline{u_{i,y2}B_{x2}} \ \overline{n_{1} u_{i,y1}} + \overline{u_{i,y1}B_{x1}} \ \overline{n_{2} u_{i,y2}}} \right) \frac{\overline{B_{x1}}+\overline{B_{x2}}}{4\pi m_i}, \label{eq:caasymavg} \\
\overline{\Delta {\mathsf K}_{\sigma,{\rm asym}}} & = & \frac{\overline{K_{\sigma,x,{\rm out}}}}{\overline{n_{{\rm out}} u_{i,x,{\rm out}}}} - \left( \frac{\overline{u_{i,y1}B_{x1}} \ \overline{u_{i,y2}B_{x2}}}{\overline{u_{i,y2}B_{x2}} \ \overline{n_{1} u_{i,y1}} + \overline{u_{i,y1}B_{x1}} \ \overline{n_{2} u_{i,y2}}} \right) \nonumber \\ & & \left( \frac{\overline{K_{\sigma,y1}}}{\overline{u_{i,y1} B_{x1}}} + \frac{\overline{K_{\sigma,y2}}}{\overline{u_{i,y2} B_{x2}}}\right), \label{eq:deltakavg} \\
\overline{\Delta {\mathsf H}_{\sigma,{\rm asym}}} & = & \frac{\overline{H_{\sigma,x,{\rm out}}}}{\overline{n_{{\rm out}} u_{i,x,{\rm out}}}} - \left( \frac{\overline{u_{i,y1}B_{x1}} \ \overline{u_{i,y2}B_{x2}}}{\overline{u_{i,y2}B_{x2}} \ \overline{n_{1} u_{i,y1}} + \overline{u_{i,y1}B_{x1}} \ \overline{n_{2} u_{i,y2}}} \right) \nonumber \\ && \left( \frac{\overline{H_{\sigma,y1}}}{\overline{u_{i,y1} B_{x1}}} + \frac{\overline{H_{\sigma,y2}}}{\overline{u_{i,y2} B_{x2}}}\right) , \label{eq:hasymavg} \\
\overline{\Delta {\mathsf Q}_{\sigma,{\rm asym}}} & = & \frac{\overline{Q_{\sigma,x,\rm out}}}{\overline{n_{{\rm out}} u_{i,x,{\rm out}}}} - \left( \frac{\overline{u_{i,y1}B_{x1}} \ \overline{u_{i,y2}B_{x2}}}{\overline{u_{i,y2}B_{x2}} \ \overline{n_{1} u_{i,y1}} + \overline{u_{i,y1}B_{x1}} \ \overline{n_{2} u_{i,y2}}} \right) \nonumber \\ && \left( \frac{\overline{Q_{\sigma,y1}}}{\overline{u_{i,y1} B_{x1}}} + \frac{\overline{Q_{\sigma,y2}}}{\overline{u_{i,y2} B_{x2}}}\right). \label{eq:qasymavg}
\end{eqnarray}

The interpretation of Eq.~(\ref{eq:cva5}) is similar to the analogous expression in Ref.~\cite{shay_electron_2014}, with some generalizations.  The equation is a statement of conservation of total energy, which is achieved when the net energy flux into the upstream edges of the control volume equals the net energy flux through the downstream edges.  Since magnetic energy diminishes during reconnection, the incoming effective magnetic enthalpy per particle $m_i \overline{v_{A,{\rm asym}}^2}$ can be thought of as being partitioned into a change in the effective species bulk kinetic energy per particle $\overline{\Delta {\mathsf K}_{\sigma,{\rm asym}}}$, a change in effective species enthalpy per particle $\overline{\Delta {\mathsf H}_{\sigma,{\rm asym}}}$, a change in the effective species heat flux per particle $\overline{\Delta {\mathsf Q}_{\sigma,{\rm asym}}}$, and the remaining magnetic enthalpy per particle that exits the downstream edge of the control volume. We reiterate that these expressions are nearly first-principles with no scaling assumptions made.

One key result of Eqs.~(\ref{eq:caasymavg})-(\ref{eq:qasymavg}) is that they give the first-principles prescription for weighting the upstream and downstream flux densities in the control volume analysis.  For better perspective, we consider the symmetric limit of these equations. Letting $n_1 = n_2 \equiv n_{{\rm in}}$ and similarly dropping the 1 and 2 subscripts for other upstream plasma parameters, the equations become
\begin{eqnarray}
\overline{v_{A, \rm sym}^2} & = & \frac{\overline{B_{x}} \ \overline{u_{i,y}B_{x}}}{4\pi m_i \overline{n_{{\rm in}} u_{i,y}}}  \\
\overline{\Delta {\mathsf K}_{\sigma,{\rm asym}}} & = & \frac{\overline{K_{\sigma,x,{\rm out}}}}{\overline{n_{{\rm out}} u_{i,x,{\rm out}}}} - \frac{\overline{K_{\sigma,y}}}{\overline{n_{{\rm in}} u_{i,y}}}, \label{eq:deltaksym} \\
\overline{\Delta {\mathsf H}_{\sigma,{\rm asym}}} & = & \frac{\overline{H_{\sigma,x,{\rm out}}}}{\overline{n_{{\rm out}} u_{i,x,{\rm out}}}} - \frac{\overline{H_{\sigma,y}}}{\overline{n_{{\rm in}} u_{i,y}}}, \\
\overline{\Delta {\mathsf Q}_{\sigma,{\rm asym}}} & = & \frac{\overline{Q_{\sigma,x,\rm out}}}{\overline{n_{{\rm out}} u_{i,x,{\rm out}}}} - \frac{\overline{Q_{\sigma,y}}}{\overline{n_{{\rm in}} u_{i,y}}}. \label{eq:qsym}
\end{eqnarray}
These expressions elucidate that the first-principles weighting is by the effective ion flux density $n u_i$, as opposed to simply averaging the flux densities or weighting the flux densities by the number density $n$.

Now, for perspective and to make connections with previous work, we consider the energy partition result in Eqs.~(\ref{eq:cva5})-(\ref{eq:qasymavg}) upon applying a scaling analysis.  Upon using scaling, averages over edges of the control volume are replaced by characteristic values on the edges, {\it e.g.,} $\overline{n_1 u_{i,y1}} \sim n_1 u_{i,y1}$, where we follow the notation convention of using the quantity without the overbar to be its characteristic value. The scaled version of Eq.~(\ref{eq:cva5}) is 
\begin{equation}
m_i v_{A,{\rm asym}}^2  \sim \sum_\sigma \left(\Delta {\mathsf K}_{\sigma,{\rm asym}} + \Delta {\mathsf H}_{\sigma,{\rm asym}} +\Delta {\mathsf Q}_{\sigma,{\rm asym}}\right) + \frac{S_{x, \rm out}}{n_{{\rm out}} u_{i,x,{\rm out}}}, \label{eq:cva5scaling}
\end{equation}
and scaling Eqs.~(\ref{eq:caasymavg})-(\ref{eq:qasymavg}) gives
\begin{eqnarray}
v_{A, \rm asym}^2 & = & \left( \frac{B_{x1} B_{x2}}{B_{x2} n_{1} + B_{x1} n_{2}} \right) \frac{B_{x1}+B_{x2}}{4\pi m_i}, \label{eq:caasym} \\
\Delta {\mathsf K}_{\sigma,{\rm asym}} & = & \frac{1}{2} m_i u_{{i,x,\rm out}}^2 - \frac{1}{2}m_i \left(\frac{B_{x2} n_1 u_{i,y1}^2 + B_{x1} n_2 u_{i,y2}^2}{B_{x2} n_{1}+B_{x1}n_{2}}\right), \label{eq:deltak} \\
\Delta {\mathsf H}_{\sigma,{\rm asym}} & = & {\mathsf H}_{\sigma,{\rm out}} - {\mathsf H}_{\sigma,{\rm in}}, \label{eq:hasym2} \\
\Delta {\mathsf Q}_{\sigma,{\rm asym}} & = & \frac{Q_{\sigma, \rm out}}{n_{{\rm out}} u_{{\rm out}}} - \frac{B_{x2} Q_{\sigma,y1}/u_{i,y1}+B_{x1} Q_{\sigma,y2}/u_{i,y2}}{B_{x2} n_{1} +B_{x1} n_{2}}, \label{eq:qasym2}
\end{eqnarray}
where
\begin{equation}
     {\mathsf H}_{\sigma,{\rm out}} = \frac{3}{2} k_B T_{\sigma,{\rm out}} + k_B T_{\sigma,xx,{\rm out}} \label{eq:houtdef}
\end{equation}
and
\begin{equation}
    {\mathsf H}_{\sigma,{\rm in}} = \frac{B_{x2} n_1 {\mathsf H}_{\sigma,y1} +B_{x1} n_2 {\mathsf H}_{\sigma,y2}}{B_{x2}n_{1}+B_{x1}n_{2}}. \label{eq:hindef}
\end{equation}
We discuss each expression in turn.  In Eq.~(\ref{eq:caasym}), $v_{A, \rm asym}$ is exactly the asymmetric Alfv\'en speed \cite{cassak_scaling_2007}, which was the result obtained in Ref.~\cite{shay_electron_2014}. To obtain Eq.~(\ref{eq:deltak}), we use the definition of bulk kinetic energy flux density ${\bf K}_{\sigma} = E_{\sigma,K} {\bf u_\sigma} =m_\sigma n u_\sigma^2 {\bf u}_\sigma/2$.  Also, we drop the electron bulk kinetic energy flux in the scaling sense since at the edges of the control volume the bulk flow velocities ${\bf u}_\sigma$ are expected to be approximately equal for both species, but the electron mass $m_e$ is much smaller than the ion mass $m_i$.  Because the bulk flow speeds $u_{i,y1}$ and $u_{i,y2}$ on the upstream edges tend to be on the order of 0.1 of the outflow speed $u_{i,x,{\rm out}}$, the term with the minus sign in Eq.~(\ref{eq:deltak}) is at the 1\% level compared to $(1/2) m_i u_{i,x,{\rm out}}^2$ and can typically be ignored, so that the change in kinetic energy per particle is $\Delta {\mathsf K}_{\sigma,{\rm asym}} \simeq (1/2)m_i u_{i,x,{\rm out}}^2$.  In writing Eq.~(\ref{eq:hasym2}), we use the definition of the enthalpy flux density ${\bf H}_{\sigma} = (E_{\sigma,\rm int} {\bf I} + {\bf P}_\sigma) \cdot {\bf u}_\sigma$ and $E_{\sigma,\rm int}=(3/2) n k_B T_\sigma$, where $T_\sigma = (1/3n_\sigma k_B)\int m_\sigma v_{\sigma}^2 f_\sigma d^3v$ is the (effective) temperature that describes the spread in a phase space density regardless of whether it is in local thermodynamic equilibrium.  
%Then, we define the outgoing and incoming enthalpies per particle as
%\begin{equation}
%     {\mathsf H}_{\sigma,{\rm out}} = \frac{3}{2} k_B T_{\sigma,{\rm out}} + k_B T_{\sigma,xx,{\rm out}}  \label{eq:houtdef}
%\end{equation}
%and
%\begin{equation}
%    {\mathsf H}_{\sigma,{\rm in}} = \frac{B_{x2} n_1 {\mathsf H}_{\sigma,y1} +B_{x1} n_2 {\mathsf H}_{\sigma,y2}}{B_{x2}n_{1}+B_{x1}n_{2}}, \label{eq:hindef}
%\end{equation}
%which 
Equations~(\ref{eq:houtdef}) and (\ref{eq:hindef}) are the outgoing and incoming enthalpies per particle, which follow because $H_{\sigma,y1} = E_{\sigma,{\rm int},1} u_{\sigma,y1} + {\bf \hat{y}} \cdot ({\bf P}_{\sigma 1} \cdot {\bf u}_1) \simeq [(3/2) k_B T_{\sigma1}+k_B T_{\sigma, yy,1}]n_1 u_{i,y1}$ is the characteristic upstream enthalpy flux density (assuming the diagonal pressure tensor elements dominate the off-diagonal elements) and similarly for $H_{\sigma,y2}$, while the characteristic downstream enthalpy flux density is $H_{\sigma,x,{\rm out}} = E_{\sigma,{\rm out}} u_{\sigma,x,{\rm out}} + {\bf \hat{x}} \cdot ({\bf P}_\sigma \cdot {\bf u}) \simeq [(3/2) k_B T_{\sigma,{\rm out}} + k_B T_{\sigma,xx,{\rm out}}] n_{{\rm out}} u_{i,x,{\rm out}}.$ Equation~(\ref{eq:qasym2}) follows directly from the scaling analysis.

To close this section, we compare and contrast our results to previous results obtained in Ref.~\cite{shay_electron_2014}, elucidating the key new features of the present study. In the limit in which $S_{x,{\rm out}}$ and $\Delta {\mathsf Q}_{\sigma,{\rm asym}}$ vanish and the pressure tensors are isotropic, Eq.~(\ref{eq:cva5scaling}) reduces to the results in Ref.~\cite{shay_electron_2014}.  Thus, Eq.~(\ref{eq:cva5scaling}) generalizes the previous result for general (non-isotropic) pressure tensors, retains the downstream Poynting flux, and displays how heat fluxes should be treated if they are retained in the analysis.  Similarly, Eq.~(\ref{eq:cva5}) generalizes the previous work without using a scaling analysis.

It has been discussed in numerous previous studies that half the incoming magnetic enthalpy flux goes to bulk kinetic energy flux and the other half goes to plasma enthalpy flux [{\it e.g.,} \cite{Priest00,birn2010scaling,shay_electron_2014}], while simulations \cite{aunai_2011} have shown the equipartition does not occur in kinetic systems.  Our analysis provides insight on this.  The equipartition of the magnetic enthalpy flux follows from Eq.~(\ref{eq:cva5}) or (\ref{eq:cva5scaling}) in the limit of vanishing $\Delta {\mathsf Q}_{\sigma,{\rm asym}}$ and $S_{x,{\rm out}}$ and under the assumption that $u_{{\rm out}} = v_{A,{\rm asym}}$.  Thus, the equipartition of magnetic enthalpy to kinetic energy and plasma enthalpy does not hold when the heat flux and outgoing Poynting flux are not negligible.  Indeed, there is a growing literature recognizing the potential importance of heat flux in the reconnection process \cite{yang2017energy,Du_ApJ_2018,Du_energy_2020_PRE,Cassak_PiD1_2022,Barbhuiya_PRE_2024,Barbhuiya_ApJ_2026}.  In addition, the outflow speed is sub-Alfv\'enic in some regimes of reconnection [{\it e.g.,} \cite{haggerty_reduction_2018,li_effect_2021,giai_suppression_2024}].  Thus, it is not generally the case that the magnetic enthalpy flux is actually equipartitioned into outflowing kinetic enthalpy flux and plasma enthalpy flux.  Equations~(\ref{eq:cva5}) and (\ref{eq:cva5scaling}) by themselves cannot be used to solve for the partition from first principles; other information about the system must be employed to find the partition of energy.

We now elaborate on the changes relative to previous work as a result of allowing the pressures to be tensors, which implicitly was previously taken into account within the hybrid approach by Ref.~\cite{aunai_2011}. In Ref.~\cite{shay_electron_2014}, they defined the effective inflowing (upstream) temperature $T_{\sigma,{\rm in}}$ as
\begin{equation}
T_{\sigma,\rm in}=\frac{B_{x2} n_1 T_{\sigma 1} +B_{x1}n_2T_{\sigma 2}}{B_{x2} n_1 +B_{x1}n_2}.
\label{eq:t_shay}
\end{equation}
Should no heating take place within the control volume, this is the temperature of the mixed upstream plasma as it comes out in the exhaust \cite{shay_electron_2014}. To convert from temperature to plasma enthalpy per particle, previous authors [{\it e.g.,} \cite{eastwood_energy_2013,shay_electron_2014}] scaled their temperature changes by $\Gamma = \gamma/(\gamma-1) = 5/2$, where $\gamma = 5/3$ is the ratio of specific heats. Thus, our Eq.~(\ref{eq:hindef}) is the non-isotropic generalization of the previous results, as it reduces to $(5/2) k_B T_{\sigma,\rm in}$ in the isotropic limit. We emphasize a key point that the inflowing effective enthalpy per particle depends on the $yy$ element of the temperature tensors, while the outflowing enthalpy per particle depends on the $xx$ element of the temperature tensors since those are the elements that arise by taking the component of the full enthalpy flux density normal to the surface of the control volume (assuming off-diagonal elements are smaller than diagonal elements).

In Ref.~\cite{shay_electron_2014} and other previous works \cite{phan_electron_2013,phan_ion_2014}, the quantity $\Delta T_\sigma / m_i v_{A,{\rm asym}}^2$, where 
\begin{equation}
\Delta T_\sigma = T_{\sigma,{\rm out}}-T_{\sigma,{\rm in}}, \label{eq:deltaTdef}
\end{equation}
was studied.  It was found empirically in satellite observations of asymmetric reconnection \cite{phan_electron_2013,phan_ion_2014} and numerical simulations of symmetric reconnection \cite{shay_electron_2014} that $\Delta T_\sigma / m_i v_{A,{\rm asym}}^2$ was approximately constant for both ions and electrons.  Scaling the result by 5/2 with the assumption that the plasma is isotropic revealed that the enthalpy per particle, which in our notation is $\Delta {\mathsf H}_{\sigma,{\rm asym}}$, was also approximately a constant times $m_i v_{A,{\rm asym}}^2$. Although Eq.~(\ref{eq:cva5}) hints at a greater richness to the energy partition problem, in the present study we investigate $\Delta {\mathsf H}_{\sigma,{\rm asym}} / m_i v_{A,{\rm asym}}^2$ to quantify solely the partition into plasma enthalpy and to facilitate comparison of our work to previous work. All the terms in Eq.~(\ref{eq:cva5}) were treated in Ref.~\cite{aunai_2011} in a hybrid (kinetic ion, fluid electron) context, but a more thorough analysis using a fully kinetic approach should be investigated in future work.

\section{Numerical Simulations}
\label{sec:sim}

We use the {\tt p3d} PIC code \cite{zeiler_three-dimensional_2002}. Particle momenta and positions are advanced via the relativistic Boris algorithm \cite{birdsall_plasma_2004}. The trapezoidal leapfrog algorithm \cite{guzdar} advances Faraday's law and the Amp\'ere-Maxwell law. The multigrid Poisson solver is used to clean electric fields and maintain charge conservation every 10 time steps \cite{trottenberg_multigrid_2007}. 

Masses and charges are normalized to ion values $m_i$ and $e$, and velocities to the Alfv\'en speed $v_{A0}=B_0/(4\pi m_in_0)^{1/2}$ based on an arbitrary reference magnetic field strength $B_0$ and number density $n_0$. Lengths and times are normalized to ion inertial lengths $d_{i0}=c/\omega_{pi0} = (m_i c^2 / 4 \pi n_0 e^2)^{1/2}$ and inverse ion cyclotron frequency $\Omega_{ci0}^{-1}=(eB_0/m_ic)^{-1}$, respectively, where $c$ is the speed of light. Temperatures are 
%given in energy units and 
normalized to $m_iv^2_{A0}/k_B$. Electric fields are normalized to $E_0=v_{A0}B_0/c$. 

\begin{table*}
\centering
\caption{Initial asymptotic upstream plasma parameters for the simulations in this study: reconnecting magnetic field $B$, electron and ion number density $n_\sigma$, electron temperature $T_e$, and ion temperature $T_i$. For each, values are given on both the 1 and 2 sides of the current sheets.  In bold are the plasma parameters that are asymmetric for that given simulation. Each simulation is labeled corresponding to their asymmetry: S is for the symmetric simulation, A is for asymmetric simulations, and B, n, and T describe which variables are asymmetric.  Also given for each simulation is the system size $L_x \times L_y$, the time step $\Delta t$, and the grid scale $\Delta x = \Delta y$.}
%\resizebox{\textwidth}{!}{%
\begin{tabular}{c|c|c|c|c|c|c|c|c|c|c|c} \hline
\textbf{Label}& \multicolumn{2}{c|}{\textbf{\begin{tabular}[c]{@{}c@{}}Magnetic\\ Field \\ ($B_0$)\end{tabular}}} & \multicolumn{2}{c|}{\textbf{{\begin{tabular}[c]{@{}c@{}}Density \\ $(n_0)$\end{tabular}}}} & \multicolumn{2}{c|}{\textbf{\begin{tabular}[c]{@{}c@{}c@{}}Electron\\ Temperature \\($m_i v^2_{A0}$) \end{tabular}}} & \multicolumn{2}{c|}{\textbf{\begin{tabular}[c]{@{}c@{}c@{}}Ion\\ Temperature \\($m_i v^2_{A0}$) \end{tabular}}}& \multicolumn{2}{c|}{\textbf{\begin{tabular}[c]{@{}c@{}}System \\ Size\\ ($d_{i0}$)\end{tabular}}} & \textbf{\begin{tabular}[c]{@{}c@{}} Time \\ step\\  ($\Omega^{-1}_{ci0}$)\end{tabular}} \\ \hline  
& \textit{$B_1$} & \textit{$B_2$}  & \textit{$n_1$} & \textit{$n_2$} & \textit{$T_{e1}$} & \textit{$T_{e2}$} & \textit{$T_{i1}$} & \textit{$T_{i2}$} & \textit{$L_x$} & \textit{$L_y$} &\textit{$\Delta t$} \\ \hline
S1& 1.00 & 1.00 & 0.33 & 0.33 & 0.250 & 0.250 & 0.750 & 0.750 & 200 & 100 & 0.0025 \\ \hline
ABn1 & \textbf{0.90} & 1.00 & \textbf{0.43} & 0.33 & 0.250 & 0.250 & 0.750 & 0.750 & 160 & 80 & 0.0025 \\ \hline
ABn2 & \textbf{0.75} & 1.00 & \textbf{0.55} & 0.33 & 0.250 & 0.250 & 0.750 & 0.750 & 156 & 78 &0.0025 \\ \hline
ABn3 & \textbf{0.60} & 1.00 & \textbf{0.65} & 0.33 & 0.250 & 0.250 & 0.750 & 0.750 & 140 & 70 &0.0025\\ \hline
ABT1& \textbf{0.90} & 1.00 & 0.33 & 0.33 & \textbf{0.322} & 0.250 & \textbf{0.966} & 0.750 & 200 & 100 &0.0022\\ \hline
ABT2& \textbf{\textbf{0.75}} & 1.00 & 0.33 & 0.33 & \textbf{0.416} & 0.250 & \textbf{1.247} & 0.750 & 200 & 100 &0.0020\\ \hline
ABT3& \textbf{\textbf{0.60}} & 1.00 & 0.33 & 0.33 & \textbf{0.492} & 0.250 & \textbf{1.477} & 0.750 & 200 & 100 &0.0020\\ \hline
AnT1& 1.00 & 1.00 & \textbf{0.44} & \textbf{0.22} & \textbf{0.188} &\textbf{ 0.375} & \textbf{0.563} & \textbf{1.125} & 150 & 75 &0.0025\\ \hline
\end{tabular}%}
\label{tab:simparameters}
\end{table*}

We perform 2D simulations of antiparallel magnetic reconnection with system size $L_x$ and $L_y$, where $x$ is along the outflow direction and $y$ is along the inflow direction.  We select system sizes such that $L_x$ is at least $40 \ d_i$, where $d_i$ is the asymmetric version of the ion inertial length presented in Ref.~\cite{cassak_sim_2009}. This system size is sufficiently large to ensure the ions are fully coupled to the reconnection process \cite{pyakurel_2019}. In order to keep the system sizes approximately the same in units of $d_i$ across simulations with different upstream parameters, we must use different system sizes in normalized distance units $d_{i0}$. The system sizes in $d_{i0}$ for each simulation are given in Table~\ref{tab:simparameters}. 

The ion-to-electron mass ratio $m_i/m_e=25$ and the normalized speed of light $c/v_{A0}=15$. Previous studies show that a low ion-to-electron mass ratio may affect the efficiency of heating electrons \cite{shay_electron_2014,li_particle_2019}, which we discuss further in Section~\ref{sec:discussion}. Particle time steps $\Delta t$ are selected to be $\sim10\%$ of the smallest time scale for each simulation, which is typically the smaller inverse electron plasma frequency of the two upstream regions. The time step for each simulation is given in Table~\ref{tab:simparameters}. The electric and magnetic field time steps are one-third the particle time steps for all simulations to resolve light waves. The number of cells in each direction for all simulations are $N_x = 8192$ and $N_y = 4096$. This choice ensures that the grid scales $\Delta x = \Delta y$ are smaller than the smallest length scale in the system, which is typically the smaller Debye length of the two upstream regions. The initial number of particles-per-grid cell (ppg) used is 100 for all simulations, and the particles are weighted. 

\begin{figure*}[t]  
\centering
\includegraphics[width=1.0\textwidth]{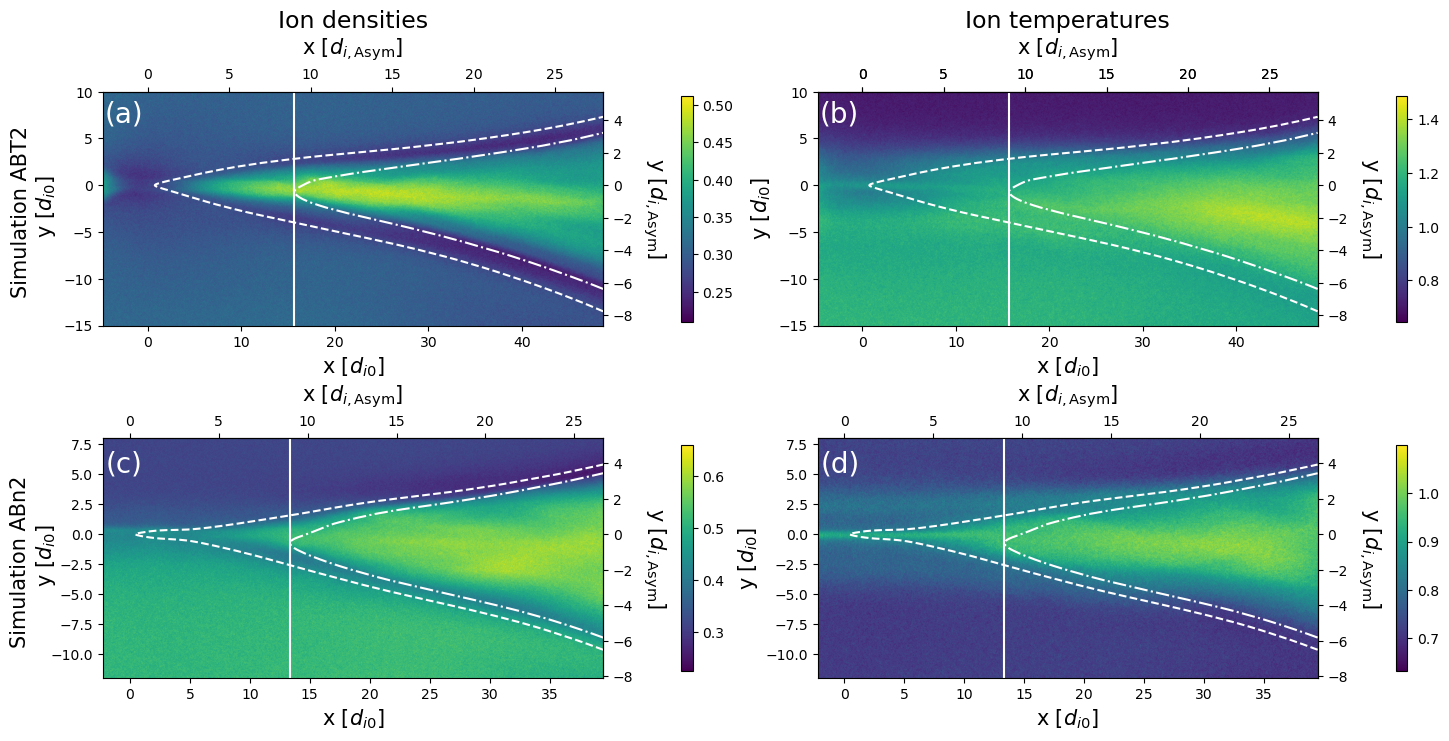}
  \caption{Exhaust regions in asymmetric reconnection simulations in (a) and (b) an asymmetric magnetic field and temperature simulation (ABT2), and (c) and (d) an asymmetric magnetic field and density simulation (ABn2).  The left column is ion density $n_i$, and the right column is ion temperature $T_i$. The dashed lines are separatrices. The vertical solid lines are $9 \ d_{i,{\rm asym}}$ downstream of the X-line. The dash-dot lines are magnetic field lines that are tangent to the line at $9 \ d_{i,{\rm asym}}$. The $x$ and $y$ coordinates are shifted so that the X-line is at the origin.} 
\label{fig:2dplots}
\end{figure*}

For the initial conditions, we use a double current sheet configuration so that we can use periodic boundary conditions in both directions. The initial magnetic field is described by a double $\tanh$ profile with asymmetric magnetic fields, given by
\begin{eqnarray}
B_x(y) &=& \left(\frac{B_2+B_1}{2}\right)\left[\tanh{\left(\frac{y-0.25L_y}{w_0}\right)}\nonumber\right. \\ 
&&\left. -\tanh{\left(\frac{y-0.75L_y}{w_0}\right)} +\tanh{\left(\frac{y-1.25L_y}{w_0}\right)}\right. \nonumber \\ & & \left. -\tanh{\left(\frac{y+0.25L_y}{w_0}\right)}+1\right] +\frac{B_2-B_1}{2},
\label{eqn:bprofile}
\end{eqnarray}
where $w_0$ is the initial thickness of the current sheet, equal to 1.0 for all simulations, and $B_1$ and $B_2$ are the initial asymptotic magnetic field strengths on sides ``1" and ``2" of the current sheets. No initial out-of-plane (guide) magnetic field is used. The initial ion and electron temperature profiles are constructed similarly to the initial magnetic field, having the form
\begin{eqnarray}
T_\sigma(y) &=& \left(\frac{T_{\sigma2}-T_{\sigma1}}{2}\right) \left[\tanh{\left(\frac{y-0.25L_y}{w_0}\right)}\nonumber\right. \\ 
&&\left. -\tanh{\left(\frac{y-0.75L_y}{w_0}\right)} +\tanh{\left(\frac{y-1.25L_y}{w_0}\right)} \right. \nonumber \\ && \left. -\tanh{\left(\frac{y+0.25L_y}{w_0}\right)}+1\right] +\frac{T_{\sigma2}+T_{\sigma1}}{2}.
\label{eqn:tprofile}
\end{eqnarray}
Here, $T_{\sigma1}$ and $T_{\sigma2}$ are the initial asymptotic temperatures on each side of the current sheets, and $\sigma$ is either ``i" for ions or ``e" for electrons. The initial ratio of the ion to electron temperatures is $T_i/T_e=3$ for all simulations, which is chosen to be similar to characteristic temperature ratios of 4-12 in Earth's magnetosphere \cite{wang2012spatial}. The initial electron and ion density profiles are calculated to enforce magnetohydrodynamic pressure balance using the initial magnetic field and temperature profiles in Eqs.~(\ref{eqn:bprofile}) and (\ref{eqn:tprofile}) according to
\begin{equation}
n_\sigma(y) = \frac{0.5\{B_1^2-[B_x(y)]^2\}+n_1(T_{e1}+T_{i1})}{T_i(y)+T_e(y)},
\label{eqn:nprofile}
\end{equation}
where $n_1$ and $n_2$ are the initial asymptotic number density on sides 1 and 2 (assuming singly charged ions and quasi-neutrality). This initial condition is not a kinetic equilibrium, and produces transient effects early in the simulation. This approach has been used many times previously, and should not affect our study because we are investigating heating in the steady-state phase of reconnection. We perform a reference symmetric simulation (S1), a set of simulations with asymmetric magnetic field and density (ABn1-3) but symmetric temperature, a set of simulations with asymmetric magnetic field and temperature (ABT1-3) but symmetric density, and a simulation with asymmetric density and temperature (AnT1) but symmetric magnetic field. The asymptotic physical parameters for all simulations are given in Table \ref{tab:simparameters}. Even though realistic density ratios for Earth's magnetosphere can be a factor of 10 or more, we only use up to a density ratio of 2 because we desire to keep one variable fixed and larger density asymmetries would require one density being low and the other being high, and the high density would decrease the Debye length that needs to be resolved in the simulations and therefore substantially increase the computational cost, which is undesirable for a parametric study.
%larger density asymmetries would require fixed plasma parameters to be large or small which would require significantly more resources than the present simulations. 
We expect the parameter ranges we use are sufficient to study trends that can then be extrapolated to realistic values. The initial phase space densities of both species are drifting Maxwellians \cite{zeiler_three-dimensional_2002}. 

Magnetic reconnection is initiated by a small perturbation $\delta {\bf B}$ to the magnetic field of the form
\begin{eqnarray}
\delta B_x(x,y) &=&-B_{{\rm pert}}\sin{\left(\frac{2\pi x}{L_x}\right)}\sin{\left(\frac{4\pi y}{L_y}\right)}, \\
\delta B_y(x,y) &=&B_{{\rm pert}}\left(\frac{L_y}{2L_x}\right)\cos{\left(\frac{2\pi x}{L_x}\right)}\left[1-\cos{\left(\frac{4\pi y}{L_y}\right)}\right],
\label{eqn:pertprofile}
\end{eqnarray}
where $B_{pert} = 0.05$ is the initial magnitude of the perturbation. Simulations are evolved until reconnection reaches a steady state. The reconnection rate is measured as the time rate of change of the difference in the flux function $\psi$ between the X-line and O-line, where the flux function is related to the in-plane magnetic field ${\bf B}_\perp$ via ${\bf B}_\perp = {\bf \hat{z}} \times \nabla \psi$.  For each simulation, we identify the steady state as when the reconnection rate is approximately constant for a period of at least 20 $\Omega^{-1}_{ci0}$ (not shown), with the selected time picked in the middle of the steady region. Each steady state time is inspected to assess if there are secondary islands that would cloud the analysis, and if they are prevalent, we choose a different time when islands are less dynamically important. For 2D plots shown in the next section, the simulation data is time averaged to reduce the impact of particle noise and small scale waves.  We average over 100 particle time steps following the time step in question, as was done in previous studies [{\it e.g.,} Ref.~\cite{haggerty_competition_2015}].

As this study is about heating, it is crucial to confirm that numerical heating is sufficiently less than physical heating.  For all simulations, we find total energy is conserved to 1.6\% or better. For comparison, in simulation S1, which is the simulation with the worst energy conservation, internal energy of electrons increases by 4.3\% of the total energy, and ion internal energy increases by 9.6\% of the total energy. The increase in ion internal energy is significantly larger than numerical error, which indicates that the ion heating we observe in the simulation is a result of physical processes and is not caused by numerical error. The increase in electron internal energy is larger than the numerical error but not by as much, so numerical errors may be more significant for electron heating.

\section{Results}
\label{sec:results}

To give an overview of representative simulation results, we show 2D plots of the exhaust region and its surrounding area in Figure~\ref{fig:2dplots} of the ion density in panels (a) and (b) and the ion temperature in panels (c) and (d). The top row is for simulation ABT2 with asymmetric magnetic fields and temperatures, while the bottom row is for run ABn2 with asymmetric magnetic fields and densities. The dashed lines are separatrices, given by the contour of the magnetic flux function $\psi$ with value $\psi_X$ of the magnetic flux function at the X-line. The solid vertical lines are $9 \ d_{i,{\rm asym}}$ downstream of the X-line. The dash-dot lines are the magnetic field lines in the exhaust that are tangent to the line at $9 \ d_{i,{\rm asym}}$, (corresponding to $x= 15.67$ for ABT2 and $x = 13.35$ for ABn2). We map these magnetic field lines by identifying the extrema of $\psi$ between the separatrices along the vertical cut locations and plotting the magnetic field lines with those values of $\psi$. It is visible in these plots that in the exhaust region the downstream quantities vary significantly along the $y$ direction, so the distinction between the maximum and average values on the downstream edges has the potential to be important.

We now present results for the gains in electron and ion temperature and enthalpy per particle from our simulations. First, we need to define a rectangular control volume, which is typically sketched as having all four corners on separatrices. In asymmetric reconnection, this idealized control volume typically does not exist [see also Ref.~\cite{aunai_2011}].  The approach used in Ref.~\cite{shay_electron_2014} for symmetric reconnection was to define the downstream edge as 9 $d_i$ away from the X-line, where the density used in the calculation of the ion inertial scale $d_i$ is the upstream density. An analogous approach for asymmetric reconnection would require the ion inertial length to be changed to its asymmetric form \cite{cassak_sim_2009} $d_{i,{\rm asym}}=(m_i c^2/4\pi n_{\rm out} e^2)^{1/2}$, where the asymmetric downstream density is\cite{cassak_scaling_2007} $n_{\rm out} = (n_1 B_{x2} + n_2 B_{x1}) / (B_{x1} + B_{x2})$. 
%However, this approach does not give physically meaningful results for this study. The reason is that if the downstream edge of the control volume is 9 $d_{i,\rm asym}$ from the X-line, then the upstream edges intersect the separatrix approximately 1.5 $d_{i,{\rm asym}}$ upstream of the X-line in both upstream directions. 
However, this approach does not give a viable control volume for the full slate of simulations in this study. The reason is that if the downstream edge of the control volume is 9 $d_{i,\rm asym}$ from the X-line, then the upstream edges intersect the separatrix approximately 1.5 $d_{i,{\rm asym}}$ upstream of the X-line in both upstream directions. However, within the ion diffusion region in asymmetric reconnection, the ions from the two sides mix differentially on the two sides due to ions undergoing Speiser orbits.  When there are asymmetries, the hotter or denser sides develop a band that is cooler or less dense than the asymptotic plasma, with the reverse effect on the other side. We find that for the control volume defined using $d_{i,\rm asym}$, the upstream edges go through the regions where the ions mix for some of the simulations, which skews the upstream fluxes in the offending simulations. Since we want a single definition of the control volume to work for all simulations, we do not use this approach for defining the control volume.
%However, within the ion diffusion region in asymmetric reconnection, the ions from the two sides mix due to ions undergoing Speiser orbits.  The hotter or more dense sides develop a band that is cooler or less dense than the asymptotic plasma, with the reverse effect on the other side.  We find that for this control volume, the upstream edges go through the regions where the ions mix, leading to results that are not physically meaningful.

\begin{figure}[t]  
\centering
\includegraphics[width=3.4in]{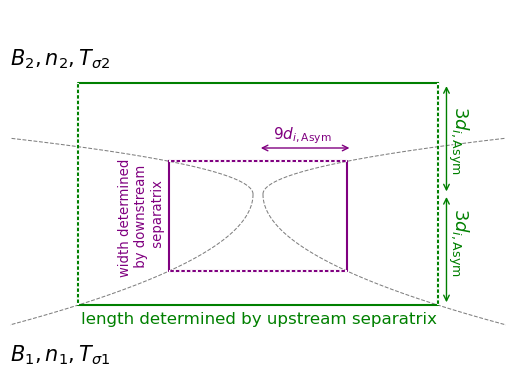}
  \caption{A sketch presenting the methodology used to evaluate numerical simulation parameters at control volume boundaries. The dashed grey line is the separatrix, with the weak and strong magnetic field sides labeled 1 and 2, respectively. To ensure the control volume extends far enough upstream to avoid kinetic effects near the X-line, we define the green rectangle with a thickness of 3 $d_{i,\rm Asym}$ in each upstream direction from the X-line. The upstream boundaries of the control volume are defined as the solid green lines. Because the island preferentially grows towards the weak magnetic field side, the downstream edges of the green control volume (dashed green lines) extend past the separatrix on the strong field side, which would skew control volume averages. To obtain parameters on the downstream edge of an appropriate control volume, we define the purple rectangle to extend 9 $d_{i,\rm Asym}$ downstream in each direction from the X-line. The downstream edges of the control volume are taken between the separatrices on the purple rectangle (the solid purple lines).}
\label{fig:controlvol}
\end{figure}

To address this issue, we need a control volume that extends further in the upstream direction. We devise a procedure sketched in Fig.~\ref{fig:controlvol}. We choose the distance of the upstream edges of the control volume from the X-line in each direction. We get similar results for distances of $3 \ d_{i,{\rm asym}}$ and $5 \ d_{i,{\rm asym}}$, which suggests that the values are properly representative of the upstream plasma properties. A distance upstream of 3 $d_{i,\rm asym}$ is also approximately the distance upstream where the ion bulk flow velocity begins to deviate from the electron bulk flow velocity for all of the simulations, which is therefore a good representation of the location of the upstream edge of the ion diffusion region. Therefore, for the balance of the study, we present the results with the upstream edges of the control volume at $3 \ d_{i,{\rm asym}}$ from the X-line in both upstream directions.  For the length of the upstream edge of the control volume in the $x$ direction, it is well-known that the magnetic island preferentially grows into the weak magnetic field side [{\it e.g.}, \cite{cassak_scaling_2007}], which implies that there is an asymmetry in the distance to the separatrices for the upstream edges on the two sides.  We take the length of the control volume on the weak magnetic field side to extend to the separatrices.  Then, the length of the upstream edge on the strong magnetic field side is chosen as the same length so that the control volume is rectangular (the green solid lines in Fig.~\ref{fig:controlvol}). For all simulations, the distance between the separatrices on the strong magnetic field side $3 \ d_{i,{\rm asym}}$ upstream of the X-line is larger than it is the same distance upstream on the weak magnetic field side. This implies that the upstream edge of the chosen control volume on the strong magnetic field side extends only a part of the upstream region on the strong magnetic field side. Because the upstream region is reasonably uniform along $x$, this choice of control volume should not adversely affect our results.  For the downstream edges of the control volume, having the upstream edges at 3 $d_{i,\rm asym}$ leads to downstream edges that are significantly further downstream than the 9 $d_{i,\rm asym}$ used in previous studies (the green dashed lines in Fig.~\ref{fig:controlvol}). In our simulation, the downstream edges extend significantly into the exhaust region and into the islands, which introduces structure that is not present in the exhaust proper. Because it was found in Ref.~\cite{shay_electron_2014} that the heating is relatively uniform in the exhaust region as a function of downstream distance $x$, instead of using the downstream edge of the control volume we use a vertical edge that is 9 $d_{i,\rm asym}$ downstream on the positive $x$ side of the X-line (the solid purple lines in Fig.~\ref{fig:controlvol}). For the downstream edge on the $-x$ side, we take it to be at the separatrix which matches the $y$ location at the bottom of the downstream edge on the positive $x$ side, and the top is chosen so that the left and right downstream edges are the same length. In the simulations, we do not assume that the downstream quantities are the same on either side; rather, we add the two together. To validate that the construction of this control volume analysis is reasonable, we compare the downstream edge results in simulation ABT3, which is expected to be the worst case. We measure the average ion temperature on the downstream edges of the purple and green control volumes but only between the separatrices. We find that they agree within 8\%. This level of error is acceptable for the present study. Moreover, for a separate simulation of run S1 that output the heat flux, we find that the fluxes into and out of a rectangular control volume balance within about 1\%, which shows the simulations can be used to assess a steady-state theory as is carried out here. We are unable to validate the balance of energy fluxes in the asymmetric reconnection simulations because the output does not include heat flux.

To quantify the temperature gains during asymmetric reconnection, we calculate temperatures at the upstream and downstream edges of the control volume using two distinct methods. The first is to simply take the average of the effective temperature $\overline{T_\sigma}$ on each edge of the control volume, where the effective temperature is $T_\sigma = (T_{\sigma, xx}+T_{\sigma, yy}+T_{\sigma, zz})/3$, and use Eq.~(\ref{eq:deltaTdef}) to find $\overline{\Delta T}_\sigma$. The second method is to weigh the temperature on each edge of the control volume by the density, so that the weighted temperature $\overline{T_{\sigma,{\rm weighted}}} = \overline{P_\sigma}/\overline {n_\sigma}$, and $ \overline{\Delta T_{\sigma,{\rm weighted}}} = \overline{\Delta T_{\sigma,{\rm weighted, out}}} - \overline{\Delta T_{\sigma,{\rm weighted,in}}}$. We also calculate the change in the enthalpy per particle, $\overline{\Delta \mathcal{H}_{\sigma,\rm asym}}$ directly using Eq.~(\ref{eq:hasymavg}). We compare these quantities to the asymmetric upstream Alfv\'en speed squared $v^2_{A,\rm asym}$ defined in Eq.~(\ref{eq:caasym}). We find that for all simulations, the weighted Alfv\`en speed $\overline{v_{A,\rm asym}^2}$ in Eq.~(\ref{eq:caasymavg}) agrees with $v_{A,\rm asym}^2$ in Eq.~(\ref{eq:caasym}) within 3\%, so the results are not sensitive to Alfv\'en speed weighting.

\begin{figure*}[!t]  \centering{\includegraphics[width=0.78\textwidth]{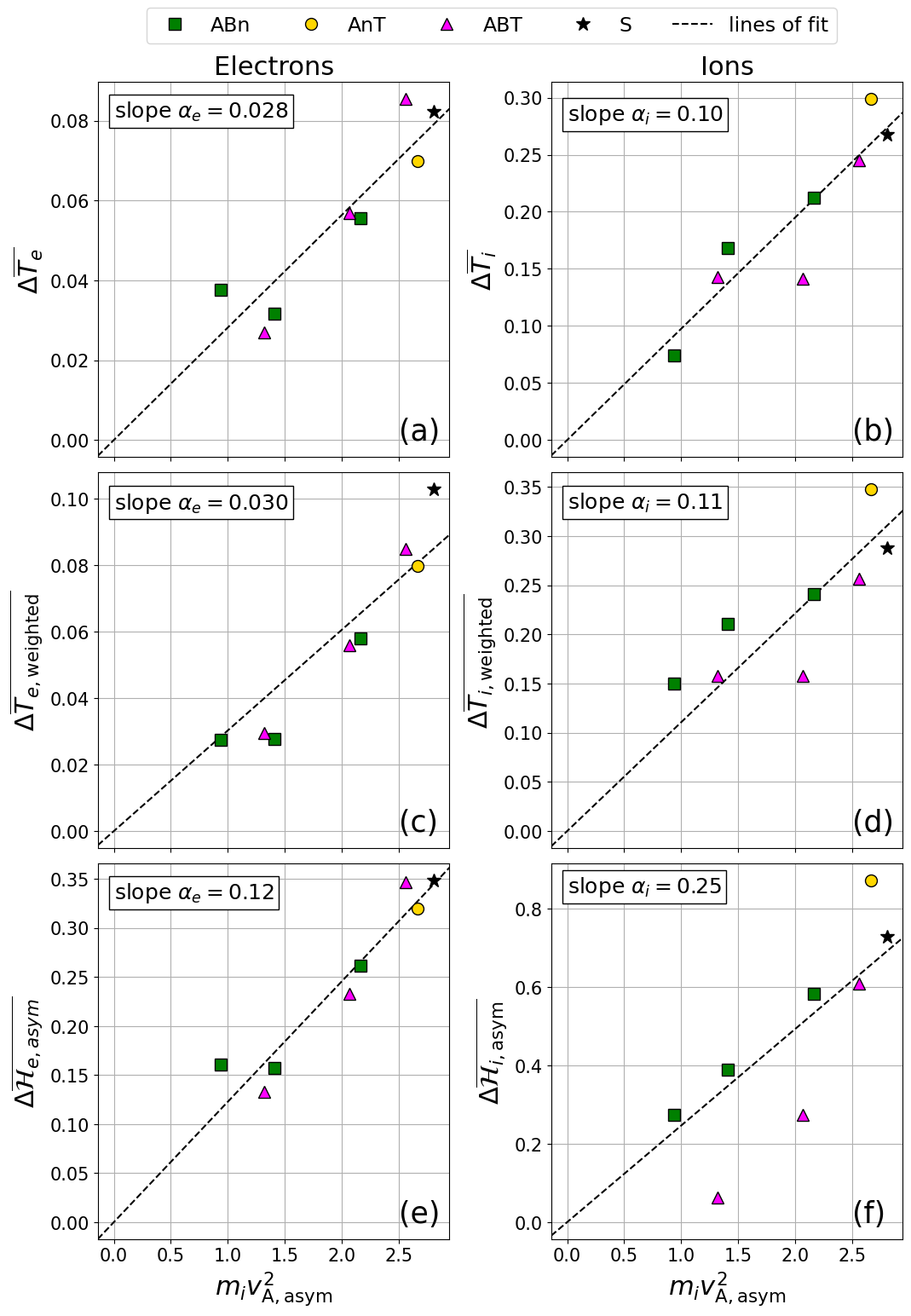}}
  \caption{Scatter plots of changes between downstream and upstream quantities for (a), (c), and (e) electrons and (b), (d), and (f) ions from the suite of simulations in Table~\ref{tab:simparameters}. (a) and (b) Changes in the temperature $\Delta \overline{T_\sigma}$ measured by averaging the temperature values on the four edges of the control volume domain and using Eq.~(\ref{eq:deltaTdef}).  (c) and (d) Similar to (a) and (b) but measuring $\overline{\Delta T_{\sigma,{\rm weighted}}}$ using the average temperature as the averaged pressure divided by the average number density. (e) and (f) Change in enthalpy per particle $\overline{\Delta {\mathsf H}_{\sigma,{\rm asym}}}$ from Eq.~(\ref{eq:hasymavg}). Black stars are for the symmetric case (S1), green squares are for asymmetric magnetic field and density (ABn1-3), magenta triangles are for asymmetric magnetic field and temperature (ABT1-3), and gold circles are for asymmetric temperatures and densities (AnT1). The dashed lines are the best fit lines with a forced zero intercept, and the slopes $\alpha_\sigma$ are given in the legends.}
\label{fig:preliminary}
\end{figure*}

Figure \ref{fig:preliminary} presents the results of this analysis. In the figure, each type of initial asymmetry has its own labeling. Black stars are for the symmetric case, S1. Yellow circles are the asymmetric upstream temperature and density case, AnT1. Green squares are asymmetric upstream magnetic field and density cases, ABn1-3. Lastly, magenta triangles are the asymmetric upstream magnetic field and temperature cases, ABT1-3. 

Panel (a) shows the average electron temperature difference $\Delta \overline{T_e}$ as a function of $m v_{A,\rm asym}^2$. We find a linear trend between the two quantities. Here and in what follows, we present a linear least squares best fit both with a forced zero intercept (as shown in the plots) and without forcing a zero intercept (not shown). We do so to evaluate if forcing a zero intercept significantly alters the slope.  The slope of the line of fit is $\alpha_e=0.028$ when forcing a zero intercept. If the intercept is not forced to be zero, the slope is $\alpha_e = 0.030$.  For this panel and others, we will compare our results to previous symmetric reconnection simulations and asymmetric reconnection satellite observations in the next section.

Panel (b) is analogous to panel (a), but for ions. Here, we again find the data reasonably satisfies a linear relation, with a slope of $\alpha_i=0.10$ when there is a forced zero intercept and $\alpha_i = 0.099$ without the forced intercept. 

Panels (c) and (d) are analogous to panels (a) and (b), but using the weighted average temperature difference $\overline{\Delta T_{\sigma,\rm weighted}}$ instead of $\Delta \overline{T_\sigma}$. In both cases, the slope with forced zero intercept is nearly identical to the slopes in panels (a) and (b); $\alpha_e = 0.030$ for electrons and $\alpha_i = 0.11$ for ions.  The fit changes are larger when not using a forced intercept; $\alpha_e =0.040$ and $\alpha_i = 0.083$, respectively.  The worse fitting is reasonable given that the theoretical developments in Section~\ref{sec:theoryasymT} suggest that this weighting is not a result of first principles physics.

Finally, panels (e)-(f) are analogous to the previous panels but plot the change in enthalpy per particle for electrons and ions, respectively. For electrons, the data agree well with a linear relation, with a slope of $\alpha_e=0.12$, which is the same for both a line that is forced to have a zero intercept and one that is not. The slope is approximately 5/2 of the slope in panel (a), which is the relation that would be satisfied if the electrons were purely an adiabatic gas with ratio of specific heats of 5/3. 

For the change in ion enthalpy per particle, there is significantly more scatter in the data set as a whole.  The subset of asymmetric magnetic field and density simulations (ABn, green squares), however, have a remarkably linear dependence. The asymmetric magnetic field and temperature simulations (ABT, magenta triangles) simulations do not follow the same linear trend.  Performing a linear fit reveals a slope of $\alpha_i = 0.25$ for a line with a forced zero intercept and $\alpha_i = 0.32$ without forcing the zero intercept.  Despite the large scatter, the slope with forced zero intercept is close to 5/2 of the slope of the average temperature plots, which is the relation for adiabatic ions.  However, since the enthalpy flux per particle follows essentially rigorously from first-principles, the scatter for the ABT simulations suggests that the ions violate the adiabatic approximation that have been used in most previous studies.  This further raises the question of whether the linear dependence on incoming magnetic enthalpy per particle persists for ion enthalpy per particle.  Answering this question will require further investigations, specifically focusing on the physical cause of the ion heating when the temperature is symmetric.  

\section{Discussion}
\label{sec:discussion}

We now discuss how the results of our simulation study compare to previous numerical and observational studies, starting with electron heating.  In Ref.~\cite{shay_electron_2014}, it was found in PIC simulations of symmetric reconnection that the electron heating was dependent on the electron-to-ion mass ratio.  For a mass ratio of $m_i/m_e = 25$ as done in the present study, they found the slope of the electron temperature gain as a function of the upstream Alfv\'en speed squared was $\alpha_e = 0.035$.  Their electron temperature gain was measured using the average value of the electron temperature $\overline{\Delta T}_e$ along the control volume edges.  Our comparable result, from Fig.~\ref{fig:preliminary}(a), is $\alpha_e = 0.028,$ which is within 20\% of their result. This suggests that, at least for the parameters used in the present study, the proportionality of the average electron temperature gain to the Alfv\'en speed squared (or, alternately, the incoming magnetic enthalpy per particle) that was shown to hold for symmetric reconnection also holds for asymmetric reconnection with a similar slope.

To directly compare to satellite observations, we would need to know how $\alpha_e$ scales with electron mass, which we are not carrying out in the present work.  Rather, we point out that in Ref.~\cite{shay_electron_2014}, they argued that the mass ratio scaling of their symmetric reconnection simulations extrapolated to realistic proton-to-electron mass ratio values gives a slope of $\alpha_e = 0.020,$ which is in good agreement with observations \cite{phan_electron_2013} that had $\alpha_e=0.017$ for dayside magnetopause data.  The same extrapolation, if it holds for asymmetric reconnection, would correspond to $\alpha_e = 0.016$ for the present study, which is also very close to the observations.  We argue that the agreement of our asymmetric simulations with a comparable mass ratio to the symmetric simulations in Ref.~\cite{shay_electron_2014} provide some supporting evidence that their assumption that the same mass ratio scaling holds for asymmetric reconnection is reasonable.  It was also noted in Ref.~\cite{oieroset_scaling_2023} that their result of $\alpha_e = 0.02$ for magnetotail reconnection data, which is mostly symmetric, also agrees with previous dayside observations and the numerical simulations.

For the heating of the ions, it was shown in satellite observations of nearly anti-parallel reconnection in the solar wind \cite{drake_ion_2009} that the proton heating was approximately proportional to the incoming magnetic enthalpy per particle with slope $\alpha_i = 0.13$, where the heating was based on the average temperatures.  A similar result was found for asymmetric reconnection at Earth's dayside magnetopause where the average temperature was defined as the average pressure divided by the average density \cite{phan_ion_2014} and in the heliospheric current sheet using the average temperature \cite{phan2022parker}, both using the asymmetric Alfv\'en speed.  It was shown in simulations of symmetric reconnection with small electron-to-ion temperature ratio  \cite{haggerty_competition_2015} that the ion heating was proportional to the magnetic enthalpy per particle with slope near the observationally obtained 0.13.  In our simulations of asymmetric reconnection, we find a slope of $\alpha_i = 0.10$ or 0.11, depending on whether or not the intercept is forced to be zero.  Therefore, at least for the simulations in this study, our results provide evidence that the symmetric reconnection results found previously do also work for asymmetric reconnection, as was previously assumed without evidence. Thus, the simulations in this study largely agree with previous simulations and observations and provide evidence to support previous assumptions.

%\begin{figure*}[t]  
%\centering
%\includegraphics[width=1.0\textwidth]{plots/1dplots.png}
%  \caption{1D vertical cuts of ion density (magenta) and ion temperature (green) across the exhaust $9 \ d_{i,{\rm asym}}$ downstream of the X-line for the (a) ABn2 and (b) ABT2 simulations. Dashed lines indicate locations of separatrices. The $y$ coordinate is shifted so that the X-line is at $y = 0$. }
%\label{fig:1dplots}
%\end{figure*}

We now turn to a discussion of an interesting and potentially important geometrical interpretation of the energy partition study in Sec.~\ref{sec:theoryasymT}.  We first consider the effective upstream enthalpy per particle given in Eq.~(\ref{eq:hindef}).  Dividing both the numerator and denominator by $B_{x2} n_1$ gives
\begin{equation}
{\mathsf H}_{\sigma,\rm in}=\frac{{\mathsf H}_{\sigma 1} + (B_{x1}n_2/B_{x2} n_1) {\mathsf H}_{\sigma 2}}{1 + (B_{x1}n_2/B_{x2} n_1)}.
\label{eq:hindef2}
\end{equation}
It was previously shown that asymmetries cause structural changes in the diffusion region \cite{cassak_scaling_2007}.
Within the diffusion region, the stagnation point shifts towards the side of the diffusion region with a weaker inflowing mass flux. It was shown that the location of the stagnation point within the diffusion region is quantified by
\begin{equation}
\frac{\delta_{s2}}{\delta_{s1}}=\frac{B_{x1} n_2}{B_{x2} n_1},
\label{eq:sdist}
\end{equation}
where $\delta_{s1}$ and $\delta_{s2}$ are the distances from the stagnation point to the upstream edges of the diffusion region on the 1 and 2 sides, respectively. Substituting this result into Eq.~(\ref{eq:hindef2}) and scaling the numerator and denominator by $\delta_{s1}$ gives
\begin{equation}
{\mathsf H}_{\sigma, \rm in} = \frac{\delta_{s1}}{2\delta} {\mathsf H}_{\sigma 1} + \frac{\delta_{s2}}{2\delta}{\mathsf H}_{\sigma 2}.  
\label{eq:h_scaled_shay}    
\end{equation}
where $2\delta = \delta_{s1}+\delta_{s2}$ is the full thickness of the diffusion region.  An analogous derivation leads to a similar result for the square of the asymmetric Alfv\'en speed $v^2_{A,\rm  asym}$. Using its definition in Eq.~(\ref{eq:caasym}), we find
\begin{equation}
    v^2_{A,\rm asym} = 
    \frac{\delta_{s1}}{2\delta}v^2_{A1}+\frac{\delta_{s2}}{2\delta}v^2_{A2},
    \label{eq:alfvenvelocityasym}
\end{equation}
where $v^2_{A1} = B^2_{x1}/4\pi m_i n_1$ and $v^2_{A2}= B^2_{x2}/4\pi m_i n_2$ are the squared Alfv\'en speeds in the two upstream plasmas.  Similarly, the effective upstream kinetic energy per particle is equivalent to $(1/2)m_i u_1^2 (\delta_{s1}/2\delta) + (1/2)m_i u_2^2 (\delta_{s2}/2\delta)$, which has the same form as the other two.  Finally, a brief derivation shows the effective asymmetric upstream heat flux per particle flux has an analogous form of $(Q_{\sigma,y1}/n_1 u_{y1})(\delta_{s1}/2\delta) + (Q_{\sigma,y2}/n_2 u_{y2})(\delta_{s2}/2\delta)$. Interestingly, the quantity that satisfies a similar relation to the other quantities is the heat flux density divided by the number density flux, rather than the heat flux per particle itself.

These geometrical results lead to a potentially important interpretation about how energies per particle from the upstream regions mix during asymmetric reconnection. The derivations in the previous paragraph show that the contribution of each upstream energy source (magnetic enthalpy, plasma enthalpy, bulk kinetic energy, and heat flux per particle flux) to the effective upstream energy source is weighted by the location of the stagnation point.

This result suggests that the geometry of the diffusion region is important to the intermixing of the upstream plasmas, and therefore is important to the energy partition of asymmetric reconnection.  The geometrical effect is controlled by the stagnation point, not the X-line. It also raises a provocative question -- does the energy distribution from the upstream regions mix fully within the diffusion region, or does segregation from the two sides persist into the downstream regions? It is outside the scope of the current study to systematically answer this question and we leave it for future work.

\section{Conclusions}
\label{sec:conc}

In this study, we theoretically and numerically investigate the energy partition in asymmetric magnetic reconnection, with an emphasis on downstream heating of ions and electrons.  We perform a control volume analysis of the (ion) diffusion region, extending past work on the subject in a number of important ways.  First, while previous theoretical analyses did not retain the downstream Poynting vector or heat flux density, we retain both in our analysis and obtain expressions for their contributions to the energy partition in asymmetric reconnection.  By retaining these terms, we extend the results in Ref.~\cite{aunai_2011} that the inflowing magnetic energy (or more precisely, the magnetic enthalpy per particle) is not generally equipartitioned between bulk kinetic and internal energy.

Second, we use a technique that employs formally exact average values on the control volume edges rather than a scaling analysis. We find the first-principles weighting of the values of fluxes on the control volume edges is the asymmetrically weighted number density flux.  This is in contrast with previous simulation and observational results that measured the temperatures as the averages of the values themselves or as the average pressure divided by the average density.  Our result is physically reasonable, as the control volume analysis compares fluxes across its edges in the steady state, so the weighting must be sensitive to the speed at which the quantities pass through the control volume boundary. When we apply a scaling analysis to the first-principle results, we reproduce previous results that employed scaling from the start.  

Third, we use a fully kinetic analysis for which the plasma pressure can be a tensor, as opposed to previous analysis that assumed the plasma is in local thermodynamic equilibrium with a ratio of specific heats of 5/3.  The result is that the incoming and outgoing enthalpy fluxes retain information about particular elements of the pressure tensor rather than only depending on the effective temperature, {\it i.e.,} the trace of the temperature tensor.  We find that this distinction does not have much of an effect for the electron heating metrics used in this study, but does for the ions (especially the asymmetric magnetic field and temperature cases). This suggests that the adiabatic approximation for ions is violated in asymmetric reconnection and should be used only with caution for studies of the energy partition in asymmetric reconnection.

Then, we perform a numerical study of the downstream heating in asymmetric reconnection, which we believe has not been carried out previously.  We use 2D particle-in-cell simulations of anti-parallel reconnection.  The simulations include systems with asymmetric magnetic field and temperature with symmetric density, asymmetric magnetic field and density with symmetric temperature, and asymmetric density and temperature with symmetric magnetic field.  We also include a symmetric reconnection benchmark case.  We find that our simulation results are consistent both with previous simulations of symmetric reconnection and with satellite observations of asymmetric reconnection (when adjusted for our unrealistic electron-to-ion mass ratio). In particular, we find agreement with the empirical proportionality between the temperature increase during reconnection and the ion mass times the (asymmetric) Alfv\'en speed squared, {\it i.e.,} the upstream magnetic enthalpy per particle.
%We find that our simulation results are consistent both with previous simulations of symmetric reconnection and with satellite observations of asymmetric reconnection (when adjusted for our unrealistic electron-to-ion mass ratio), namely that the empirical proportionality between the temperature increase during reconnection and the ion mass times the (asymmetric) Alfv\'en speed squared, {\it i.e.,} the upstream magnetic enthalpy per particle. 
Thus, our results provide numerical evidence in support of previously used assumptions that the symmetric heating results previously obtained numerically apply to asymmetric reconnection. We expect our results will be important for a number of naturally occurring reconnection settings, including the dayside magnetopause of Earth and other planets, the solar wind, and the heliospheric current sheet. 

Finally, we point out a potentially important insight that the geometric substructure of the asymmetric diffusion region underlies the expressions in the energy partition analysis.  This suggests that the physical nature of the energy partition is different on the two sides of the diffusion region, and therefore impacts the downstream structure of the plasma in the exhaust.  We hypothesize that a deeper insight into the scaling and physics of the energy partition in asymmetric reconnection could be obtained by explicitly treating the geometry of the diffusion region relative to the location of the stagnation point.  This should be an avenue for future work.

There are many other avenues for future work on the energy partition in asymmetric reconnection.  In the present study, we focus on the ion and electron heating between the downstream and upstream regions.  We develop the framework for the study of the downstream Poynting vector and the heat flux, but do not analyze either quantity in this study. Numerically and physically analyzing their role in the energy partition should be carried out for future work.  Also, while we aggregated the scaling of the energy partition for all sets of simulations (ABT, ABn, and AnT), there are trends that may be distinct between the different parameter scans which could warrant future study; the approaches by Refs.~\cite{haggerty_competition_2015,li_effect_2021} including the effects of changing plasma beta could be useful in this regard.

The present simulation study confirms that the electron and ion heating in anti-parallel asymmetric reconnection is proportional to the incoming magnetic enthalpy per particle, as was previously hypothesized and confirmed with observational data \cite{phan_electron_2013,phan_ion_2014}. However, while the enthalpy per particle gain for electrons follows the same trend, the ion enthalpy per particle does not. This points to ion physics that departs from previously determined linear relations. Moreover, the physical mechanisms for the heating, which have been extensively studied for symmetric reconnection \cite{drake_electron_2006,drake_ion_2009, haggerty_competition_2015,li_effect_2021}, need to be reassessed for how they work in asymmetric reconnection.  We will address this topic in a future study.

Other future work should include extensions of the present study, for example, by varying the plasma parameters more broadly than done here, varying the electron mass, including a guide magnetic field, and including upstream bulk flow shear. These extensions will facilitate comparisons of theoretical and numerical results to other settings where asymmetric reconnection occurs, including the solar wind and the heliospheric current sheet. Moreover, a guide field is expected to affect heating in the exhaust [{\it e.g.,} \cite{dahlin_parallel_2016}]. Three-dimensional and guide field effects are also expected to be important for asymmetric reconnection as they introduce diamagnetic drifts and drift waves \cite{huba1977lower,swisdak2003diamagnetic,ergun2017drift}, which potentially impact the nature of the heating and the energy partition.  It would be interesting to apply the results of the present study to address how the local energy partition impacts meso- and macro-scale physics in the settings in which reconnection takes place. Future work should also include the partition of energy in asymmetric reconnection as an element of turbulence, as the energy partition and driving dynamics may differ from the energy partition in isolated spontaneous reconnection in a single current sheet \cite{pezzi2021dissipation}, and the energy partition in electron-only reconnection \cite{phan2018electron} for which the energy partition is expected to be different at the electron diffusion region scale than it is for the ion diffusion region for symmetric \cite{shi2022laboratory} and asymmetric \cite{eastwood2020energy} reconnection.  It would also be interesting to extend the present results to reconnection that is also asymmetric in the outflow direction. Such a study was carried out using the fluid approach for symmetric upstream parameters \cite{oka2008magnetic,murphy2010magnetic}, but we are not aware of any complete studies of reconnection that is asymmetric in both the upstream and downstream directions.

\begin{acknowledgments}
We are grateful to Chris Fowler for helpful comments on the manuscript. AAV and PAC gratefully acknowledge support by NASA FINESST grant 80NSSC23K1620. CCH was supported in part by NSF-CAREER Grant AGS-2338131 and MAS was supported by NASA grants 80NSSC24K0172 and 80NSSC24K0559. This research used resources of the National Energy Research Scientific Computing Center (NERSC), a U.S. Department of Energy Office of Science User Facility located at Lawrence Berkeley National Laboratory, operated under Contract DE‐AC02‐05CH11231 using NERSC Award FES‐ERCAP0027083. PAC is grateful to the Bartol Research Institute at the University of Delaware for support to work on this study, and MAS is grateful to Clemson University for support to work on this study.
\end{acknowledgments}

\section*{Data Availability Statement}
The data that support the findings of this study will be placed at a repository before publication.

\end{document}